\documentclass[runningheads]{llncs}
\usepackage[T1]{fontenc}
\usepackage{graphicx}
\usepackage{amsmath,amssymb,mathtools}
\usepackage{enumitem}
\usepackage{xcolor}
\usepackage{hyperref}
\usepackage{booktabs}
\usepackage{algorithm}
\usepackage{algpseudocode}
\usepackage{todonotes}

\newcommand{\R}{\mathbb{R}}

\usepackage{tabularx}
\newcolumntype{Y}{>{\raggedright\arraybackslash}X}

\begin{document}
\title{Computing Fair and Efficient Indivisible Chore Allocations with Bounded Surplus}
\titlerunning{Computing Fair and Efficient Chore Allocations with Bounded Surplus}
%
\author{Nicholas Teh}
\institute{University of Oxford, UK\\
\email{nicholas.teh@cs.ox.ac.uk}}
\maketitle              
\begin{abstract}
    We study the problem of allocating indivisible chores with additive costs, seeking allocations that are weighted envy-free up to one chore (WEF1) and fractionally Pareto optimal (fPO). Mahara (SODA 2026) recently proved that such allocations always exist, but finding one in polynomial time for general instances remains open. For every fixed constant $s$, we give a polynomial-time algorithm when there are $n$ agents and $m\le n+s$ chores. This guarantee allows for arbitrarily many agents and arbitrarily many distinct cost functions. Our approach proceeds through the prescribed quota problem. For a quota vector $q$, let $S(q)$ denote the number of chores assigned beyond the first chore in each nonempty bundle. We decide whether there is a WEF1 and fPO allocation respecting $q$, and compute one if it exists, in time $m^{S(q)}\mathrm{poly}(n,m)$. The algorithm relies on two structural observations: with positive costs and fixed bundle sizes, fPO is equivalent to minimizing the product of assigned costs; and agents who receive at most one chore impose no nontrivial WEF1 constraints. We complement the algorithm with a hardness result showing that the prescribed quota problem becomes strongly NP-hard when $S(q)$ is unbounded, even with two agent types and quotas restricted to $\{3,5\}$.
\end{abstract}

\section{Introduction}
Fair division of indivisible items is a central problem in algorithmic game theory and multi-agent systems; see, e.g.,
\cite{AmanatidisABFLMVW23,AzizLMW22} for recent surveys.
It captures settings in which tasks or resources must be divided among agents with heterogeneous preferences.
Two desiderata have been especially central in this literature: \emph{fairness} and \emph{efficiency}.
A classical fairness notion is \emph{envy-freeness} (EF), which asks that no agent prefer another agent's bundle to her own. For indivisible items, exact EF may be impossible, and much of the literature therefore studies relaxations such as envy-freeness up to one item
(EF1) \cite{LiptonMMS04}. An orthogonal desideratum is \emph{Pareto optimality} (PO), which requires that there be no alternative allocation that makes some agent better off without making anyone worse off.

The combination of approximate envy-freeness and Pareto efficiency has become a standard benchmark in indivisible fair division. For indivisible goods (i.e., items that agents value positively), this benchmark is well understood under additive valuations: maximum Nash welfare allocations are EF1 and PO \cite{CaragiannisKMPPSW19}, and subsequent work developed algorithmic and fractional-efficiency refinements \cite{BarmanKV18}. Chores (i.e., items that impose costs rather than create value) are more delicate. Moving a
chore away from one agent helps that agent but burdens another, and the
structural arguments used for goods do not transfer directly.

In this paper, we study the allocation of indivisible chores under additive costs. The chores may represent undesirable shifts, maintenance tasks, grading duties, service obligations, or administrative work, and agents may incur different costs for performing them. We allow agents to have different entitlements, and use the corresponding weighted version of EF1, called \emph{weighted envy-freeness up to one chore} (WEF1). Informally, after removing her most costly chore from her own bundle, an agent's entitlement-normalized cost should be no larger than her entitlement-normalized cost for any other agent's bundle. For efficiency, we use \emph{fractional Pareto optimality} (fPO), which rules out Pareto improvements even by fractional reallocations of chores and is therefore stronger than ordinary PO.

A recent breakthrough of Mahara~\cite{Mahara2026} shows that every additive chore instance admits an EF1 and fPO allocation and, more generally, a WEF1 and fPO allocation in the weighted-entitlement setting. This settles the existential question, but leaves open the computational one: can such an allocation be found in polynomial time when both the number of agents and the number of chores are part of the input?

We study this computational question in the few-extra-chores setting, where the number of chores exceeds the number of agents by at most a constant. Similar ``few extra items'' settings have been studied extensively for goods and mixed manna \cite{bouveret2016characterizing,feige2021tight,hsu2024existence,kurokawa2016can,lim2026efx_surplus,neoh2025counting}. 
For chores, this setting has a particularly useful WEF1 structure. If an agent receives at most one chore, then removing her most costly chore leaves zero cost. Thus, such an agent creates no nontrivial WEF1 constraint. The difficulty is therefore concentrated on agents who receive at least two chores.

For the prescribed quota problem underlying our algorithm, let $q=(q_1,\dots,q_n)$ be a quota vector, where $q_i$ is the number of chores assigned to agent $i$. We define the \emph{quota surplus} $S(q) := \sum_{i=1}^n \max\{q_i-1,0\}$.
This quantity counts the number of chores assigned beyond the first chore in each nonempty bundle. When $S(q)$ is small, only a small part of the allocation can generate nontrivial WEF1 constraints, even if the number of agents and the number of distinct cost functions are large. This parameter is the basis of our algorithms and hardness results.

\subsection{Our Contributions}

Our main contribution is a polynomial-time algorithm for computing WEF1 and fPO allocations whenever the number of chores exceeds the number of agents by at most a constant. The result is obtained through a more general prescribed quota
algorithm whose running time is controlled by the quota surplus $S(q)$. Table~
\ref{tab:landscape} summarizes the algorithmic landscape.

\begin{table}[t]
\centering
\caption{Algorithmic landscape. Results labeled by theorem or corollary number
are proved in this work; the final row details the remaining general case. FPT
means fixed-parameter tractable.}
\label{tab:landscape}
\begin{tabular}{p{0.3\linewidth} | p{0.25\linewidth} | p{0.42\linewidth}}
\hline\hline
\textbf{Setting} & \textbf{Status} & \textbf{Remarks} \\
\hline\hline
$m \le n$ &
Polynomial time &
Base case: all nonempty bundles can be singletons, so WEF1 is immediate. \\[1.5mm]
\hline
$m \le n+s$, fixed $s$ &
Polynomial time &
Theorem~\ref{thm:few-surplus} for positive costs; Corollary~\ref{cor:nonnegative-surplus} extends this to nonnegative costs. \\[1.5mm]
\hline
Prescribed $q$, fixed $S(q)$ &
$m^{S(q)}\mathrm{poly}(n,m)$ time &
Theorem~\ref{thm:prescribed-quota}. \\[1.5mm]
\hline
Prescribed $q$, $p$ chore types &
Polynomial/FPT for the stated parameters &
Theorem~\ref{thm:typed-chores}; polynomial for fixed $p$ and a fixed number of agents with quota at least two, and FPT
in $p+S(q)$. \\[1.5mm]
\hline
Prescribed $q$, unbounded $S(q)$ &
Strongly NP-hard &
Theorem~\ref{thm:quota-hardness}, even with two agent types and quotas in $\{3,5\}$. \\[1.5mm]
\hline
General $m,n$ &
Computationally open &
Existence follows from Mahara~\cite{Mahara2026}; polynomial-time
computation remains open. \\
\hline
\end{tabular}
\end{table}

\medskip \noindent
\textbf{Fractional efficiency with fixed bundle sizes.}
Our first result gives a simple way to identify fractional Pareto optimality
once the number of chores assigned to each agent is fixed. With strictly
positive additive costs, an allocation is fPO exactly when the product of
the individual chore costs, evaluated for the agents who receive those
chores, is as small as possible among all allocations with the same bundle
sizes. We state and prove this result in Section~\ref{sec:product-minimality}.

\medskip \noindent
\textbf{Prescribed quota vectors.}
We next study the problem in which the bundle sizes are fixed in advance.
Given a quota vector $q$, positive costs, and positive entitlements, we
decide whether there is a WEF1 and fPO allocation in which agent $i$ receives exactly $q_i$ chores for every $i$, and compute one if it exists,
in time $m^{S(q)}\mathrm{poly}(n,m)$. For each agent who must receive at least two chores, the algorithm guesses all but one chore in that agent's
bundle. These guessed chores determine the left-hand side of that agent's
WEF1 inequalities. The one remaining chore for each nonempty agent is
selected by a minimum-cost perfect matching whose permitted edges ensure
WEF1. A final product comparison checks fPO.

\medskip \noindent
\textbf{Few extra chores.}
The prescribed quota algorithm gives us our main result. For every
fixed constant $s$, a WEF1 and fPO allocation can be computed in polynomial
time whenever $m \le n+s$.
This guarantee allows arbitrarily many agents and imposes no restriction on the number of distinct cost functions. The proof uses the fact that, under positive costs, any WEF1 allocation with $m>n$ must assign at least one chore to every agent. 
Thus, the quota surplus of such an allocation is exactly $m-n$, which is at most $s$. We enumerate the possible positive quota vectors and apply the prescribed quota algorithm. A zero-cost preprocessing extends the result from
positive costs to nonnegative costs.

\medskip \noindent
\textbf{Few chore types.}
We also give a typed-chores extension. If chores have $p$ cost types, then the prescribed quota algorithm can guess type counts rather than individual chores.
This gives a polynomial-time algorithm for fixed $p$ and a fixed number of agents with quota at least two, and an algorithm fixed-parameter tractable in $p+S(q)$.

\medskip \noindent
\textbf{Hardness for prescribed quotas.}
Finally, we show that the dependence on $S(q)$ is meaningful. When $S(q)$ is unbounded, deciding whether a quota-respecting EF1+PO allocation exists is strongly NP-hard. The hardness holds even with positive integer costs, only two agent types, and quotas restricted to $\{3,5\}$. The same construction gives strong NP-hardness for EF1+fPO.

\subsection{Related Work}

\noindent
\textbf{Fair and efficient allocation of indivisible items.}
The fair allocation of indivisible items is a central topic in algorithmic
game theory and multi-agent systems; see, e.g.,
\cite{AmanatidisABFLMVW23,AzizLMW22} for recent surveys.
Since exact
envy-freeness can fail for indivisible items, much of the literature focuses
on relaxations such as envy-freeness up to one item (EF1).  The notion of EF1
was implicit in the work of Lipton et al.~\cite{LiptonMMS04} and became a
standard and well-studied relaxation in many subsequent works.  
For indivisible goods with additive valuations, the maximum Nash welfare allocation is EF1 and PO \cite{CaragiannisKMPPSW19}, and Barman, Krishnamurthy, and Vaish \cite{BarmanKV18} gave a pseudo-polynomial-time algorithm for finding
EF1+PO allocations and established the existence of
EF1+fPO allocations.
Several recent works have also established the non-existence of EF1+PO allocations for more general valuation classes \cite{CN26,MS26,Teh2026EF1PO}.
Brandl, Suksompong, and Teh \cite{Brandl2026} gave a characterization of MNW, which makes use of both EF1 and PO properties (the latter, implicitly) in its proof.
However, these results for goods do not transfer directly to chores, where the direction of envy and the direction of Pareto improvements interact differently.

\medskip
\noindent
\textbf{Fair and efficient chore allocation.}
Chores are significantly more delicate than goods.
Aziz et al.
\cite{AzizCIW19} studied fair allocation of indivisible goods and chores and
highlighted the difficulty of combining approximate envy-freeness with
efficiency for chores.
Several positive results were known for restricted chore instances.
Ebadian, Peters, and Shah~\cite{ebadian2022easyhard}, and independently Garg, Murhekar, and Qin~\cite{GargMQ22} gave polynomial algorithms for EF1+PO in bivalued chore instances.
Later, Garg,
Murhekar, and Qin~\cite{GargMQ23} obtained EF1+fPO allocations for
three agents and for instances with at most two disutility functions, as
well as EFX+fPO allocations for three-agent bivalued
instances.
For instances with two chore types, Aziz et al.~\cite{aziz2023twochoretypes} gave a polynomial-time algorithm for
computing EF1+fPO allocations, as well as a polynomial-time algorithm for EFX
allocations.
Mahara~\cite{Mahara2026} recently resolved the existential question for general
additive chores by proving that an EF1+fPO allocation always exists, with an extension to the weighted setting (i.e., agents with possibly unequal entitlements). 
This leaves open the computational problem of finding such allocations in polynomial time when both $n$ and $m$ are part of the input. Our work addresses this computational question in a setting not covered by constant-agent or few-type algorithms: both the number of agents and the number of distinct cost functions may be unbounded; after zero-cost preprocessing, the quota vectors considered by the algorithm have bounded quota surplus.

\medskip
\noindent
\textbf{Weighted setting (entitlements) and few-type restrictions.}
Weighted fairness notions (and, in particular, weighted envy-freeness) capture asymmetric obligations or entitlements and have been extensively studied in the goods setting \cite{ChakrabortyIgSu21,ChakrabortyScSu21,ChakrabortySeSu24,Montanary25submodular,Suksompong25,SuksompongTe22,SuksompongTe23}.
For chores, Wu, Zhang, and Zhou~\cite{WuZZ25} gave algorithms for WEF1 allocations and studied when weighted picking sequences guarantee stronger properties. Springer, Hajiaghayi, and Yami~\cite{SpringerHY24} studied almost envy-free allocations with entitlements for goods and chores.
Closest to our weighted setting, Garg, Murhekar, and Qin~\cite{garg2024weightedef1po}
proved polynomial-time WEF1+PO results for structured instances, including instances with few agent types or few chore types. Our results are orthogonal: we allow arbitrarily many agent types and chore types, but parameterize by the quota surplus $S(q)$. Moreover, our positive results target fPO, which is stronger than PO.

\medskip
\noindent
\textbf{Surplus, balancedness, and cardinality constraints.}
Our use of surplus differs from the $k$-surplus model of Akrami et al.~\cite{Akrami2023}, where extra copies of chores may be introduced. Here no chores are added and feasibility is not relaxed. The quota surplus $S(q)$ is only a measure of how far the quota vector is from assigning at most one chore to each nonempty agent.
Balanced chore allocation is another related direction. Garg, Murhekar, and Qin~\cite{garg2025efxchores} give a polynomial-time algorithm for computing a balanced fPO allocation; this implies EF1+fPO when $m\le n$ and EF2+fPO when $m\le 2n$. Our few extra chores result strengthens the scarce chores setting in a complementary way: for every fixed $s$, it computes WEF1+fPO allocations whenever $m\le n+s$, even though some agents may receive more than two chores.
More broadly, fair division under constraints has been studied for goods under category, matroid, and balancedness constraints
\cite{BiswasBarman18,Suksompong21,KawaseMahara26}, and for chores under size constraints \cite{Elkind2024choresbudget}.
These works impose feasibility constraints on the bundles, often for goods, and typically seek fairness or approximate fairness guarantees under those constraints.  
Our prescribed quota model instead prescribes the bundle cardinalities for chores. Our algorithms ask whether WEF1+fPO can be achieved for given entitlements, while our hardness result already holds for EF1+PO and EF1+fPO under equal entitlements.  
The strong NP-hardness result for exact quotas shows that even very simple cardinality prescriptions can make the fair and efficient chore problem computationally intractable when the quota surplus is unbounded.

\section{Preliminaries}

Let $N=\{1,\dots,n\}$ be the set of \emph{agents} and $M=\{1,\dots,m\}$ the set of \emph{chores}.  
Agent $i$ has an \emph{additive cost function} $c_i:2^M\to \R_{\ge 0}$, with $ c_i(S)=\sum_{j\in S}c_{ij}$.\footnote{All numerical inputs in algorithmic statements are rational.}
An \emph{allocation} is a tuple $A=(A_1,\dots,A_n)$ that partitions $M$.
For an allocation $A$, let $q(A)=(|A_1|,\dots,|A_n|)$ denote its \emph{quota vector}. 
For a vector $q\in\mathbb Z_{\ge 0}^n$ with $\sum_i q_i=m$, let $\mathcal A(q)=\{A: |A_i|=q_i \text{ for every } i\in N\}$ be the set of allocations respecting $q$. We call an allocation in $\mathcal A(q)$ \emph{quota-respecting}.

\begin{definition}[Weighted EF1 for chores]
    Let $\alpha_i>0$ be the entitlement of agent $i$.  For a set $S\subseteq M$, define $d_i^-(S) := c_i(S)-\max_{j\in S}c_{ij}$ if $S\ne\varnothing$; and $d_i^-(S) := 0$ otherwise.
    An allocation $A$ is \emph{weighted envy-free up to one chore (WEF1)} if for every ordered pair of agents $i,k$, $\frac{d_i^-(A_i)}{\alpha_i}\le \frac{c_i(A_k)}{\alpha_k}$.
\end{definition}
When all entitlements are equal, this is the usual EF1 notion for chores.
The definition uses $d_i^-(A_i)$ because, for chores, agent $i$ eliminates as much envy as possible by removing her most costly chore from her own bundle.
A fractional allocation is a matrix $x=(x_{ij})_{i\in N,j\in M}$ such that $x_{ij}\ge 0$ for every $i\in N$ and $j\in M$, and $\sum_{i\in N}x_{ij}=1$ for every $j \in M$.
Here, $x_{ij}$ is the fraction of chore $j$ assigned to agent $i$.
For each agent $i$, denote $x_i=(x_{ij})_{j\in M}$ and define $c_i(x_i):=\sum_{j\in M}c_{ij}x_{ij}$.
\begin{definition}[PO and fPO]
An allocation $A$ is \emph{Pareto optimal (PO)} if there is no allocation $B$ such that $c_i(B_i)\le c_i(A_i)$ for every $i\in N$, with strict inequality
for at least one agent. It is \emph{fractionally Pareto optimal (fPO)} if there is no fractional allocation $x$ such that $c_i(x_i)\le c_i(A_i)$ for every $i\in N$, with strict inequality for at least one agent.
\end{definition}

Clearly fPO implies PO.
We use the following standard characterization of fPO for additive costs.  It is the chore analogue of the usual weighted social cost characterization of fractional Pareto efficiency.

\begin{proposition}[fPO characterization]\label{prop:fpo-weighted}
    Assume $c_{ij}>0$ for all $i,j$. 
    An allocation $A$ is fPO if and only
    if there are weights $\lambda_1,\dots,\lambda_n>0$ such that, for every
    $j\in A_i$ and every agent $k$, $\lambda_i c_{ij}\le \lambda_k c_{kj}$.
    
    Equivalently, the same condition can be written as follows: there exist weights $\lambda_1,\ldots,\lambda_n>0$ such that, for every fractional allocation $x$, $\sum_{i\in N}\lambda_i c_i(A_i) \le \sum_{i\in N}\lambda_i c_i(x_i)$.
\end{proposition}
\begin{proof}
The ``if'' direction is immediate: if $A$ minimizes
$\sum_i \lambda_i c_i(x_i)$ for some $\lambda_i>0$, then any fractional
allocation that weakly decreases every agent's cost and strictly decreases one
agent's cost would have strictly smaller weighted cost, a contradiction.
For the converse, let $a_i=c_i(A_i)$, and consider the linear program
\[
\begin{array}{ll}
\max & \displaystyle \sum_{i\in N}\delta_i \\[2mm]
\text{s.t.}
& \displaystyle \sum_{j\in M} c_{ij}x_{ij}+\delta_i \le a_i
    \quad \forall i\in N,\\[2mm]
& \displaystyle \sum_{i\in N}x_{ij}=1
    \quad \forall j\in M,\\
& x_{ij}\ge 0 \quad \forall i,j,\\
& \delta_i\ge 0 \quad \forall i .
\end{array}
\]
A positive objective value is exactly a fractional Pareto improvement over
$A$. Since $A$ is fPO, the optimum is $0$; feasibility follows from the
fractional allocation corresponding to $A$, with $\delta_i=0$ for all $i$.

The dual, with variables $\lambda_i\ge 0$ for the first set of constraints and
free variables for the chore-assignment equalities, can be written as
\[
\begin{array}{ll}
\min & \displaystyle \sum_{i\in N}\lambda_i a_i-\sum_{j\in M}p_j \\[2mm]
\text{s.t.}
& p_j\le \lambda_i c_{ij} \quad \forall i\in N,\ j\in M,\\
& \lambda_i\ge 1 \quad \forall i\in N .
\end{array}
\]
By strong duality, there is an optimal dual solution $(\lambda,p)$ of value
$0$. In particular, $\lambda_i>0$ for every $i$. Let $\sigma(j)$ be the
agent who receives chore $j$ in $A$. Since $p_j\le \lambda_{\sigma(j)}
c_{\sigma(j)j}$ for every $j$,
\[
\sum_{j\in M} p_j
\le
\sum_{j\in M}\lambda_{\sigma(j)}c_{\sigma(j)j}
=
\sum_{i\in N}\lambda_i c_i(A_i)
=
\sum_{i\in N}\lambda_i a_i .
\]
The dual objective value is $0$, so equality must hold throughout. Therefore, for
every $j\in A_i$, we have $p_j=\lambda_i c_{ij}$. Since also
$p_j\le \lambda_k c_{kj}$ for every agent $k$, it follows that $\lambda_i c_{ij}\le \lambda_k c_{kj}$ for every $j\in A_i$ and every $k$. The equivalent weighted-cost minimization statement follows because the objective is separable over chores. \hfill $\square$
\end{proof}

\section{Product Minimality at Fixed Quotas}\label{sec:product-minimality}
Although fPO is defined against all fractional allocations, it has a simple characterization once the quota vector is fixed. 
For strictly positive costs, define $\Phi(A)=\sum_{i=1}^n\sum_{j\in A_i}\log c_{ij}$.
Then, minimizing $\Phi$ is equivalent to minimizing the product $\prod_{i=1}^n\prod_{j\in A_i} c_{ij}$.

\begin{lemma} \label{lem:quota-product}
Assume $c_{ij}>0$ for all $i,j$. An allocation $A$ is fPO if and only if
\[
\Phi(A)=\min\{\Phi(B):B\in\mathcal A(q(A))\}.
\]
Equivalently, $A$ minimizes the product of assigned costs among all
allocations with quota vector $q(A)$.
\end{lemma}

\begin{proof}
Suppose first that $A$ is fPO. By Proposition~\ref{prop:fpo-weighted}, there are
$\lambda_i>0$ such that, whenever $j\in A_i$, $\lambda_i c_{ij}\le \lambda_k c_{kj}$ for every $k$.
Let $B\in \mathcal A(q(A))$. If $j\in A_i$ and $j\in B_k$, then $\log \lambda_i+\log c_{ij}\le \log \lambda_k+\log c_{kj}$.
Summing over all chores gives us
\[
\sum_i |A_i|\log \lambda_i+\Phi(A)
\le
\sum_i |B_i|\log \lambda_i+\Phi(B).
\]
Since $B$ has the same quota vector as $A$, the $\lambda$-terms cancel.
Thus $\Phi(A)\le \Phi(B)$.
Conversely, suppose $A$ minimizes $\Phi$ over $\mathcal A(q)$, where
$q=q(A)$. Let $\ell_{ij}=\log c_{ij}$ and consider
\[
\begin{array}{ll}
\min & \displaystyle\sum_{i,j}\ell_{ij}x_{ij}\\[2mm]
\text{s.t.} & \displaystyle\sum_i x_{ij}=1 \quad \forall j\in M,\\[2mm]
& \displaystyle\sum_j x_{ij}=q_i \quad \forall i\in N,\\
& x_{ij}\ge 0 \quad \forall i,j.
\end{array}
\]
The feasible region is a transportation polytope and hence has integral extreme
points. Therefore the LP optimum is attained by an integral allocation in
$\mathcal A(q)$. Since $A$ minimizes $\Phi$ over $\mathcal A(q)$, $A$
is an optimal solution of this LP.
Its dual is
\[
\begin{array}{ll}
\max & \displaystyle\sum_j u_j+\sum_i q_i v_i\\[2mm]
\text{s.t.} & u_j+v_i\le \ell_{ij}\quad \forall i,j.
\end{array}
\]
Let $(u,v)$ be an optimal dual solution. For $j\in A_i$, complementary
slackness gives $u_j+v_i=\ell_{ij}$, while dual feasibility gives
$u_j+v_k\le \ell_{kj}$ for every $k$. Hence, $\ell_{ij}-v_i\le \ell_{kj}-v_k$.
Setting $\lambda_i=e^{-v_i}$ gives
$\lambda_i c_{ij}\le \lambda_k c_{kj}$ for every $j\in A_i$ and every $k$. Proposition~\ref{prop:fpo-weighted} implies that $A$ is
fPO. \hfill $\square$
\end{proof}

\begin{remark}
\label{rem:logs}
The min-cost matching and flow computations with edge costs $\log c_{ij}$
can be carried out without evaluating logarithms. Work instead in the ordered
multiplicative group of positive rationals: addition and subtraction of
logarithmic costs correspond to multiplication and division of rational costs,
and comparisons are performed exactly by cross-multiplication. In particular,
equality of two $\Phi$-values is equivalent to equality of the corresponding
rational products.
\end{remark}

\section{Prescribed Quotas and Quota Surplus}

We now consider the problem in which the quota vector $q$ is \emph{prescribed} as part of the input. The goal is to find an allocation in $\mathcal A(q)$ that is both WEF1 and fPO, or decide that no such allocation exists.

\begin{definition}[Quota surplus]
The quota surplus of $q$ is $S(q)=\sum_{i=1}^n \max\{q_i-1,0\}$.
Let $H(q)=\{i:q_i\ge 2\}$, $R(q)=\{i:q_i=1\}$, and $E(q)=\{i:q_i=0\}$.
Agents in $H(q)$ are called \emph{heavy agents}.
\end{definition}
Write $H=H(q)$, $R=R(q)$, $E=E(q)$, and $S=S(q)$. Since each agent in $H$
contributes at least one to $S$, we have $|H|\le S$. Moreover,
\[
\sum_{i\in H} q_i
=
\sum_{i\in H}(q_i-1)+|H|
=
S+|H|
\le 2S.
\]
Thus, at most $2S$ chores are assigned to heavy agents.

\subsection{The prescribed quota algorithm}

For a quota vector $q$, define $\Gamma(q)=\min\{\Phi(A):A\in\mathcal A(q)\}$.
By Lemma~\ref{lem:quota-product}, an allocation respecting $q$ is fPO if and
only if it has $\Phi$-value $\Gamma(q)$.
The key point is that, for an agent $h\in H(q)$, the algorithm does not need
to guess the entire bundle $A_h$. It guesses only the set
$T_h=A_h\setminus\{g_h\}$, where $g_h$ is a chore removed from $h$'s
bundle in the WEF1 comparison. The chore $g_h$ is chosen later by a matching.

In Algorithm~\ref{alg:prescribed-quota}, a tuple $(T_h)_{h\in H}$ is a partial allocation of core
chores to the heavy agents: the sets $T_h\subseteq M$ are pairwise disjoint and satisfy $|T_h|=q_h-1$ for every $h\in H$.

\begin{algorithm}[t]
\caption{\textsc{PrescribedQuota}}
\label{alg:prescribed-quota}
\begin{algorithmic}[1]
\Require Positive rational costs $c_{ij}$, positive entitlements $\alpha_i$, and
a quota vector $q$ with $\sum_i q_i=m$.
\Ensure An allocation $A\in\mathcal A(q)$ that is WEF1 and fPO, if one exists.

\State Compute an allocation $B^q \in \arg\min\{\Phi(B):B\in\mathcal A(q)\}$ by min-cost flow with edge costs $\log c_{ij}$.
\State Let $H=H(q)$, $R=R(q)$, $E=E(q)$, and $N^+=H\cup R$.

\ForAll{partial allocations $(T_h)_{h\in H}$ of core chores to the agents in $H$}
    \For{each $h\in H$}
        \State $\tau_h\gets c_h(T_h)/\alpha_h$ and  $\beta_h\gets \max_{j\in T_h} c_{hj}$
    \EndFor
    \If{$E\neq\varnothing$ and $\tau_h>0$ for some $h\in H$}
        \State \textbf{continue}
    \EndIf

    \State Let $M'=M\setminus\bigcup_{h\in H}T_h$.
\State Build a bipartite graph between $N^+$ and $M'$.    \For{each $j\in M'$}
        \For{each $r \in R$}
    \State Allow $(r,j)$ iff
    $\tau_a \le \frac{c_{aj}}{\alpha_r}$ for every $a \in H$.
\EndFor
\For{each $k \in H$}
    \State Allow $(k,j)$ iff $c_{kj} \ge \beta_k$ and
    $\tau_a \le \frac{c_a(T_k)+c_{aj}}{\alpha_k}$ for every $a \in H$.
\EndFor
    \EndFor

    \State Find a minimum-cost perfect matching $\mu$, using cost $\log c_{ij}$ for edge $(i,j)$.
    \If{no such matching exists}
        \State \textbf{continue}
    \EndIf

    \State Define $A_h=T_h\cup\{\mu(h)\}\ (h\in H)$, $A_r=\{\mu(r)\}\ (r\in R)$, $A_e=\varnothing\ (e\in E)$.
    \If{$\Phi(A)=\Phi(B^q)$}
        \State \Return $A$
    \EndIf
\EndFor

\State \Return no quota-respecting WEF1+fPO allocation exists
\end{algorithmic}
\end{algorithm}

The prescribed quota problem asks for an allocation $A\in\mathcal A(q)$ that is both WEF1 and fPO.

\begin{theorem}
\label{thm:prescribed-quota}
For positive rational costs and positive entitlements, the problem of finding a
quota-respecting WEF1 and fPO allocation for a prescribed quota vector $q$, or
deciding that none exists, can be solved in time $m^{S(q)}\mathrm{poly}(n,m)$.
\end{theorem}

\begin{proof}
For any candidate allocation $A\in \mathcal A(q)$ and any heavy agent
$h\in H(q)$, let
\[
g_h \in \arg\max_{j\in A_h} c_{hj}
\quad\text{and}\quad
T_h=A_h\setminus\{g_h\}.
\]
Then $d_h^-(A_h)=c_h(T_h)$. Thus the algorithm enumerates all possible
choices of these core sets $T_h$. Once the sets $T_h$ are fixed for all
$h\in H(q)$, it remains to choose one guard chore $g_h$ for each heavy
agent and one singleton chore for each agent in $R(q)$. Algorithm~\ref{alg:prescribed-quota} does
exactly this by a minimum-cost perfect matching.

We first prove soundness. Suppose Algorithm~\ref{alg:prescribed-quota} outputs
an allocation $A$. Agents in $R\cup E$ receive at most one chore, so
$d_i^-(A_i)=0$ for every $i\in R\cup E$. Hence all WEF1 constraints with such
an agent on the left-hand side hold automatically.

Now consider a heavy agent $h\in H$. The matching assigns $h$ the chore
$\mu(h)$. Since the edge $(h,\mu(h))$ is allowed, we have $c_{h\mu(h)}\ge \beta_h=\max_{j\in T_h}c_{hj}$.
Therefore $\mu(h)$ is a valid guard chore for $h$, and $d_h^-(A_h)=c_h(T_h)$.
Consequently, $\frac{d_h^-(A_h)}{\alpha_h}=\tau_h$.

It remains to check the right-hand side of the WEF1 inequalities. If
$e\in E$, then $A_e=\varnothing$, so the empty-agent test in
Algorithm~\ref{alg:prescribed-quota} verifies the constraints from heavy agents
to empty agents. If $r\in R$, then
$A_r=\{\mu(r)\}$, and the allowed-edge condition for $(r,\mu(r))$ gives
\[
        \tau_h\le \frac{c_{h\mu(r)}}{\alpha_r}
        =
        \frac{c_h(A_r)}{\alpha_r}
        \quad\text{for every }h\in H .
\]
If $k\in H$, then $A_k=T_k\cup\{\mu(k)\}$, and the allowed-edge condition for
$(k,\mu(k))$ gives
\[
        \tau_h
        \le
        \frac{c_h(T_k)+c_{h\mu(k)}}{\alpha_k}
        =
        \frac{c_h(A_k)}{\alpha_k}
        \quad\text{for every }h\in H .
\]
Thus $A$ is WEF1. The product comparison in the algorithm is equivalent to $\Phi(A)=\Gamma(q)$,
because all costs are positive and $B^q$ has minimum $\Phi$-value in
$\mathcal A(q)$.

We next prove completeness. Let $A^*\in\mathcal A(q)$ be any allocation that is
WEF1 and fPO. By Lemma~\ref{lem:quota-product}, $\Phi(A^*)=\Gamma(q)$.
For every heavy agent $h\in H$, choose $g_h\in\arg\max_{j\in A_h^*} c_{hj}$ and set $T_h=A_h^*\setminus\{g_h\}$.
Then $|T_h|=q_h-1$, and the algorithm considers the tuple
$(T_h)_{h\in H}$.

For this tuple, $\tau_h=\frac{c_h(T_h)}{\alpha_h}
        =
        \frac{d_h^-(A_h^*)}{\alpha_h}$.
If $E \neq \varnothing$, the WEF1 constraints of $A^*$ toward empty agents
imply that the empty-agent test passes. The residual assignment in $A^*$ gives a
perfect matching on the graph constructed by the algorithm: each agent $h\in H$ is matched to $g_h$, and each singleton agent $r\in R$ is
matched to its unique chore in $A_r^*$. The guard condition holds by definition
of $g_h$, and all allowed-edge inequalities are exactly the WEF1 inequalities of
$A^*$ from heavy agents to the corresponding target agents.

Therefore a feasible perfect matching exists in this iteration. Let $\mu$ be the
minimum-cost perfect matching chosen by the algorithm, and let $A$ be the
allocation induced by $\mu$ and the guessed cores. The matching induced by
$A^*$ is feasible, so $\Phi(A)\le \Phi(A^*)=\Gamma(q)$.
On the other hand, $A\in\mathcal A(q)$, so by the definition of $\Gamma(q)$, $\Phi(A)\ge \Gamma(q)$.
Therefore, $\Phi(A)=\Gamma(q)$, and the algorithm outputs an allocation.

It remains to bound the running time. The algorithm enumerates exactly $\sum_{h\in H}(q_h-1)=S(q)$
chores across the guessed sets $(T_h)_{h\in H}$. Hence the number of tuples is
at most $m^{S(q)}$. For each tuple, the graph construction and the perfect
matching computation take polynomial time.
The computation of $\Gamma(q)$ is also polynomial by a minimum-cost flow
formulation, with logarithmic costs handled as in Remark~\ref{rem:logs}. Thus
the total running time is $m^{S(q)}\mathrm{poly}(n,m)$. \hfill $\square$
\end{proof}

\section{Unconstrained Instances with Few Extra Chores}

We next use the prescribed quota algorithm to handle unconstrained instances when
the number of chores exceeds the number of agents by at most a constant. The key point is that, under strictly
positive costs, any WEF1 allocation with more chores than agents must give every
agent at least one chore.

\begin{theorem}
\label{thm:few-surplus}
    Assume $c_{ij}>0$ and $\alpha_i>0$. For every fixed $s\ge 0$, a WEF1 and
    fPO allocation can be computed in polynomial time whenever $m\le n+s$.
\end{theorem}

\begin{proof}
First suppose $m\le n$. Compute a minimum-cost matching that assigns each chore to a distinct agent, using edge cost $\log c_{ij}$ for assigning chore $j$ to agent $i$, implemented as in Remark~\ref{rem:logs}, and let $A$ be the induced allocation. Every agent
receives at most one chore, so $A$ is WEF1. Let $q=q(A)$. Since this
matching minimizes $\Phi$ over all allocations in which every agent receives
at most one chore, it in particular minimizes $\Phi$ over $\mathcal A(q)$.
Lemma~\ref{lem:quota-product} therefore implies that $A$ is fPO.

Now suppose $m>n$, and write $m=n+s'$ with $1\le s'\le s$. In any WEF1
allocation, every agent must receive at least one chore. Otherwise, if some agent
$k$ is empty, then another agent $i$ receives at least two chores, and strict
positivity gives us $\frac{d_i^-(A_i)}{\alpha_i}>0=\frac{c_i(A_k)}{\alpha_k}$, 
contradicting WEF1.

By Mahara's weighted-entitlement existence theorem~\cite{Mahara2026}, there exists a WEF1 and fPO allocation for the given entitlements.
Its quota vector $q$ has all entries positive, and thus, we have that
\[
S(q)=\sum_i(q_i-1)=m-n=s'.
\]
There are $\binom{n+s'-1}{s'}=n^{O(s')}$ positive quota vectors summing to $m$. We enumerate them and run
Theorem~\ref{thm:prescribed-quota} for each. The quota vector of some WEF1+fPO
allocation is among the enumerated vectors, so the algorithm outputs an
allocation for at least one vector. Since $s'\le s$, the running time is
polynomial for every fixed $s$. \hfill $\square$
\end{proof}

The strict positivity assumption can be removed for the unconstrained corollary by a standard zero-cost preprocessing.

\begin{corollary}[Nonnegative costs]\label{cor:nonnegative-surplus}
For every fixed $s\ge 0$, given nonnegative rational costs $c_{ij}$ and
positive rational entitlements $\alpha_i$, a WEF1 and fPO allocation can be
computed in polynomial time whenever $m\le n+s$.
\end{corollary}

\begin{proof}
While there is a chore $j$ and an agent $i$ with $c_{ij}=0$, assign
$j$ permanently to $i$ and remove $j$. If no chore remains, use the
empty allocation on the reduced instance. Otherwise, all remaining costs are
strictly positive, and the number of remaining chores is still at most
$n+s$. Apply Theorem~\ref{thm:few-surplus} to the reduced instance.

We now add back the removed chores. Consider a removed chore $j$ that was
assigned permanently to an agent $i$ with $c_{ij}=0$. Adding $j$ to $i$'s
bundle does not change $c_i(A_i)$, and it also does not change $d_i^-(A_i)$:
if $A_i$ already contains a positive-cost chore for $i$, the maximum
$i$-cost chore is unchanged, while if all chores in $A_i\cup\{j\}$ have
zero $i$-cost, then $d_i^-(A_i\cup\{j\})=0$. For any other agent $h$, the
cost $c_h(A_i)$ of $i$'s bundle can only increase, which can only make the
WEF1 constraint toward $i$ easier. Thus WEF1 is preserved.

For fPO, let $\bar A$ be the allocation computed for the reduced instance, and
let $A$ be the final allocation after adding back the removed chores. Suppose
for contradiction that a fractional allocation $x$ of the original instance
Pareto-dominates $A$. Let $x'$ be the restriction of $x$ to the chores that
remain after the zero-cost removals. Then $x'$ is a feasible fractional
allocation of the reduced instance. For every agent $a$,
\[
c_a(x'_a)\le c_a(x_a)\le c_a(A_a)=c_a(\bar A_a).
\]
The first inequality uses nonnegativity of costs, and the equality uses the fact
that every removed chore was added back to an agent who has zero cost for it.
If $x$ strictly decreases the cost of some agent $a$ relative to $A$, then
the displayed inequality is strict for that same agent. Therefore, $x'$ Pareto-dominates $\bar A$, contradicting fPO of $\bar A$. \hfill $\square$
\end{proof}

\section{Extensions: Typed and Identical Chores}

The prescribed quota algorithm guesses actual chores in the sets $T_h$. When
chores have few cost types, it is enough to guess how many chores of each type
appear in each such set.
We say that chores have $p$ cost types if $M$ is partitioned into
$M_1,\dots,M_p$ such that, for every type $t$ and every two chores
$j,j'\in M_t$, we have $c_{ij}=c_{ij'}$ for all agents $i$. Let
$m_t=|M_t|$, and write $c_{i,t}$ for the cost of a type-$t$ chore to agent
$i$.
\begin{theorem}
\label{thm:typed-chores}
Assume positive rational costs and positive entitlements. If chores have $p$
cost types, then the prescribed quota WEF1+fPO problem can be solved in time
\[
\left(
\prod_{a\in H(q)}
\binom{q_a+p-2}{p-1}
\right)\mathrm{poly}(n,m).
\]
In particular, the problem is polynomial-time solvable for fixed $p$ and fixed
$|H(q)|$, and is fixed-parameter tractable in $p+S(q)$.
\end{theorem}
\begin{proof}

For each agent $a\in H(q)$, guess the type-count vector
\[
z_a=(z_{a,1},\dots,z_{a,p})\in\mathbb Z_{\ge 0}^p,
\quad
\sum_{t=1}^p z_{a,t}=q_a-1.
\]
We only keep guesses satisfying $\sum_{a\in H(q)} z_{a,t}\le m_t$ for every type $t$.
For a kept guess, we realize the guessed cores by choosing, for every type
$t$, arbitrary disjoint subsets of $M_t$ of sizes $z_{a,t}$ for the heavy
agents $a\in H(q)$. This is possible precisely because
$\sum_{a\in H(q)} z_{a,t}\le m_t$. Since chores of the same type have the
same cost vector, only these type counts matter for WEF1 and for the product
objective.
The number of such guesses is at most
\[
\prod_{a\in H(q)}\binom{q_a+p-2}{p-1}.
\]

Fix one feasible guess $z=(z_a)_{a\in H(q)}$. For any agent $i$, define $C_i(z_a)=\sum_{t=1}^p z_{a,t}c_{i,t}$.
For each $a \in H(q)$, define
\[
\tau_a = \frac{C_a(z_a)}{\alpha_a}
\quad\text{and}\quad
\beta_a = \max\{c_{a,t}: z_{a,t}>0\},
\]
where the maximum is well-defined because $a\in H(q)$ implies
$\sum_t z_{a,t}=q_a-1\ge 1$.
If $E(q)\neq \varnothing$ and some $\tau_a>0$, then this guess cannot lead to a
WEF1 allocation, since a heavy agent would WEF1-envy an empty agent.

It remains to choose one residual chore for each agent in $H(q)\cup R(q)$.
Let $\rho_t=m_t-\sum_{a\in H(q)} z_{a,t}$ be the number of remaining chores of type $t$. We build a min-cost flow
instance with supply $\rho_t$ at each type $t$, and demand one at each
agent-slot in $H(q)\cup R(q)$.

A type $t$ may be sent to a singleton agent $r\in R(q)$ iff
\[
\tau_a\le \frac{c_{a,t}}{\alpha_r}
\quad \text{for every } a\in H(q).
\]
A type $t$ may be sent to a heavy agent $b\in H(q)$ iff $c_{b,t}\ge \beta_b$ and
\[
\tau_a \le \frac{C_a(z_b)+c_{a,t}}{\alpha_b}
\quad\text{for every }a\in H(q).
\]
The first condition says that the chosen residual chore can serve as the guard chore of $b$. The second condition is exactly the WEF1 constraint from every heavy agent $a$ toward $b$.

The edge cost of assigning a type-$t$ chore to agent $i$ is $\log c_{i,t}$, implemented as in Remark~\ref{rem:logs}.
Since the flow network has integral supplies and demands, an optimal flow is integral and therefore corresponds to an actual residual assignment of chores.
If this flow instance is infeasible, we discard the current guess $z$.

For the fixed guess $z$, add the core cost $\sum_{a\in H(q)}\sum_{t=1}^p z_{a,t}\log c_{a,t}$ to the minimum residual-flow cost. 
We output the resulting allocation only if
this total is $\Gamma(q)=\min\{\Phi(A):A\in\mathcal A(q)\}$, where
$\Gamma(q)$ is computed, again as in Remark~\ref{rem:logs}, by the typed
transportation problem with type supplies $m_t$, agent demands $q_i$,
and edge costs $\log c_{i,t}$.

Soundness follows because the allowed edges encode exactly the guard condition
and all WEF1 constraints whose left-hand side is nonzero. The equality with
$\Gamma(q)$ implies fPO by Lemma~\ref{lem:quota-product}. 
Completeness follows by taking any quota-respecting WEF1+fPO allocation,
recording the type counts $z_a$ of its WEF1 cores, and observing that its
residual guard/singleton assignment is a feasible integral flow for the
corresponding guess.

The fixed-parameter claim follows since
\[
\prod_{a\in H(q)}
\binom{q_a+p-2}{p-1}
\le
\prod_{a\in H(q)} p^{q_a-1}
=
p^{S(q)}
\le
(p+S(q))^{p+S(q)}.
\]
Thus the non-polynomial part of the running time is bounded by a function
only of $p+S(q)$. \hfill $\square$
\end{proof}

\begin{corollary}[Identical chores]
\label{cor:identical-chores}
Assume all chores have the same positive cost vector: for every agent $i$,
$c_{ij}=c_i$ for all chores $j$. For a prescribed quota vector $q$, every allocation in $\mathcal A(q)$ is fPO. Moreover, a quota-respecting allocation
is WEF1 if and only if
\[
\frac{(q_i-1)^+}{\alpha_i}\le \frac{q_k}{\alpha_k}
\quad
\text{for every pair of agents } i,k .
\]
Thus prescribed quota WEF1+fPO is decidable in $O(n^2)$ time for identical chores.
\end{corollary}

\begin{proof}
Since all chores are identical, every allocation with quota vector $q$ has the
same product $\prod_{i\in N} c_i^{q_i}$.
Hence every allocation in $\mathcal{A}(q)$ is fPO by
Lemma~\ref{lem:quota-product}. For WEF1,
$d_i^-(A_i)=(q_i-1)^+c_i$, while $c_i(A_k)=q_kc_i$.
Since $c_i>0$, the WEF1 inequalities are exactly
\[
\frac{(q_i-1)^+}{\alpha_i}\le \frac{q_k}{\alpha_k}
\quad \forall i,k,
\] 
as desired. \hfill $\square$
\end{proof}

\section{Hardness for Prescribed Quotas}

The algorithm of Theorem~\ref{thm:prescribed-quota} is exponential in
$S(q)$. We now show that prescribed quotas become hard when this quantity is
unbounded. The hardness holds even without entitlements, i.e., for ordinary EF1.
Here, two agent types means that there are only two distinct cost functions,
although agents of the same type may have separate quotas.

\begin{theorem}
\label{thm:quota-hardness}
It is strongly NP-hard to decide whether there exists an allocation
$A\in\mathcal A(q)$ that is EF1 and PO, even with positive integer costs, two
agent types, and $q_i\in\{3,5\}$ for every agent $i$. The same hardness holds
for EF1+fPO.
\end{theorem}

\begin{proof}
We reduce from \textsc{3-Partition}. The input consists of integers
$a_1,\dots,a_{3r}$ with
\[
\sum_{t=1}^{3r} a_t=rB
\quad\text{and}\quad
B/4<a_t<B/2
\]
for every $t$. It is strongly NP-complete to decide whether these numbers
can be partitioned into $r$ triples, each summing to $B$~\cite{GareyJohnson1990}.

Create one distinguished agent $d$ and bin agents $b_1,\dots,b_r$.
Create five special chores $h_1,\dots,h_5$ and one number chore $e_t$
for each $a_t$. Set $q_d=5$, $q_{b_s}=3$ for every $s$.
For the distinguished agent, set $c_d(h_\ell)=B$ and $c_d(e_t)=4a_t$.
For every bin agent $b_s$, set $c_{b_s}(h_\ell)=K$ and $c_{b_s}(e_t)=4a_t$,
where $K=3B$. Since $B/4<a_t<B/2$, we have $B<4a_t<2B<K$.
All costs are positive integers, and all bin agents have the same cost
function.

We first show that every quota-respecting PO allocation assigns all special
chores to $d$. Suppose some special chore $h_\ell$ is assigned to a bin
agent. Since $d$ has quota five and there are exactly five special chores,
$d$ must receive some number chore $e_t$. Swapping $h_\ell$ and $e_t$
changes $d$'s cost from $4a_t$ to $B$, and changes the bin agent's cost
from $K$ to $4a_t$. Both agents strictly improve, and all others are
unchanged. Thus the original allocation was not PO.

Now suppose a quota-respecting EF1+PO allocation exists. By the previous
paragraph, $d$ receives $\{h_1,\dots,h_5\}$, and every bin receives
three number chores. The value of $d_d^-$ on $d$'s bundle is
\[
d_d^-(\{h_1,\dots,h_5\})=5B-B=4B.
\]
For $d$ to be EF1 toward bin $b_s$, we need
\[
4B\le c_d(A_{b_s})
   = \sum_{e_t\in A_{b_s}}4a_t.
\]
Thus the three numbers assigned to each bin have sum at least $B$. Since
the total sum is $rB$, every bin must receive a triple summing exactly to
$B$. Hence the \textsc{3-Partition} instance is a yes-instance.

Conversely, suppose the \textsc{3-Partition} instance has triples
$T_1,\dots,T_r$ such that $\sum_{t\in T_s} a_t = B$ for every $s \in [r]$.
Assign all five special chores to $d$, and assign the number chores in
$T_s$ to bin agent $b_s$.

This allocation is EF1. The self-constraints are immediate from nonnegativity, so consider two distinct agents. Agent $d$'s threshold is $4B$, and $d$'s cost
for every bin bundle is $4B$. A bin agent's own bundle has cost $4B$; after removing any one chore, its
remaining own cost is at most $4B$. Since every other bin bundle also has cost
$4B$ to this agent, the EF1 constraints between bin agents hold. It is also EF1 toward $d$, because its EF1 threshold is at most $4B$, while
its cost for $d$'s bundle is $5K=15B$.

It remains to prove fPO. By Lemma~\ref{lem:quota-product}, it is enough to prove quota-wise
product optimality. In any quota-respecting allocation where a special chore
is assigned to a bin, $d$ must receive some number chore. Swapping such a pair preserves all quotas and changes the product contribution from $c_d(e_t)c_{b_s}(h_\ell)=4a_tK$ to $c_d(h_\ell)c_{b_s}(e_t)=B\cdot 4a_t$,
which is smaller because $B<K$. Repeating this swap strictly decreases the
product until all special chores are assigned to $d$. Once this holds, the
product is $B^5\prod_{t=1}^{3r}4a_t$, independent of how the number chores are assigned to the bin agents.
Therefore the constructed allocation is quota-wise product-minimizing, and
hence fPO. Since fPO implies PO, it is also EF1+PO.

Thus the prescribed quota EF1+PO and EF1+fPO instances are yes-instances exactly
when the original \textsc{3-Partition} instance is a yes-instance. The
reduction uses only integers bounded by $3B$, so the hardness is strong. \hfill $\square$
\end{proof}

\section{Conclusion}

We give a polynomial-time algorithm for computing WEF1 and fPO allocations of indivisible chores whenever $m\le n+s$ for fixed $s$. The main structural
reason is specific to chores: if an agent receives at most one chore, then
$d_i^-(A_i)=0$, so only agents with at least two chores can create nontrivial
WEF1 constraints. Combined with product minimality at fixed quotas, this gives us a prescribed quota algorithm running in time $m^{S(q)}\mathrm{poly}(n,m)$.

The hardness result shows that prescribed quotas become strongly NP-hard when
$S(q)$ is unbounded, even under severe restrictions on costs and quotas. This
leaves two natural open questions. First, can the dependence on $S(q)$ be
improved to $f(S(q))\mathrm{poly}(n,m)$? Second, already for equal entitlements, can EF1+fPO allocations be
computed in polynomial time for general unconstrained chore instances without
enumerating quota vectors?

\bibliographystyle{plain}
\bibliography{bib}

\end{document}